\documentclass[11pt]{article}

\usepackage[utf8]{inputenc}
\usepackage[T1]{fontenc}
\usepackage{lmodern}
\usepackage[a4paper,margin=2.5cm]{geometry}
\usepackage{amsmath,amssymb,amsthm,mathtools}
\usepackage{thmtools,thm-restate}
\usepackage[inline]{enumitem}
\usepackage{wrapfig}
\usepackage{tikz}
\usepackage[hidelinks]{hyperref}
\usepackage[notion]{knowledge}
\usepackage{cleveref}
\definecolor{ACMPurple}{cmyk}{0.55,1,0,0.15}
\definecolor{ACMDarkBlue}{cmyk}{1,0.58,0,0.21}
\hypersetup{colorlinks,linkcolor=ACMPurple,citecolor=ACMPurple,urlcolor=ACMDarkBlue}
\usepackage{xspace}
\newcommand{\newextmathcommand}[2]{%
    \newcommand{#1}{\ensuremath{#2}\xspace}
}

\makeatletter
\newcommand{\labeltext}[2]{%
  #1%
  \@bsphack%
  \csname phantomsection\endcsname %
  \def\@currentlabel{#1}{\label{#2}}%
  \@esphack%
}
\makeatother

\makeatletter
\newcommand{\customlabel}[2]{%
  \@bsphack%
  \csname phantomsection\endcsname %
  \def\@currentlabel{#1}{\label{#2}}%
  \@esphack%
}
\makeatother

\makeatletter
               {\list{}{\leftmargin=0pt
                        \labelwidth\z@ \itemindent-\leftmargin
                        }}%
               {\endlist}
\makeatother

\newextmathcommand{\N}{\mathbb{N}}
\newextmathcommand{\Np}{\N_{+}}
\newextmathcommand{\Z}{\mathbb{Z}}
\newextmathcommand{\Q}{\mathbb{Q}}
\newextmathcommand{\R}{\mathbb{R}}
\newextmathcommand{\X}{\mathbb{X}}

\newextmathcommand{\defeq}{\coloneqq}
\newextmathcommand{\eqdef}{\defeq}

\newcommand{\abs}[1]{\ensuremath{\lvert #1\rvert}}
\newcommand{\norm}[1]{\ensuremath{\lVert #1\rVert_{1}}}

\newcommand{\interval}[2]{\ensuremath{[#1,#2]}}
\newextmathcommand{\divides}{\mathrel{\mid}}

\newcommand{\vect}[1]{\ensuremath{\boldsymbol{#1}}}
\newextmathcommand{\ve}{\vect{e}}
\newextmathcommand{\vu}{\vect{u}}
\newextmathcommand{\vv}{\vect{v}}
\newextmathcommand{\vp}{\vect{p}}
\newextmathcommand{\vq}{\vect{q}}
\newextmathcommand{\vr}{\vect{r}}

\newextmathcommand{\Euclid}{\textnormal{\textsc{Euc3}}}
\newextmathcommand{\Run}{P_{\Euclid}}

\newextmathcommand{\EPAR}{\exists\mathrm{PA}(\Euclid{})}
\newextmathcommand{\EPAD}{\exists\mathrm{PAD}}
\newextmathcommand{\me}{\mathbin{\texttt{-=}}}

\definecolor{eucnext}{HTML}{D55E00}
\definecolor{eucfirst}{HTML}{009E73}
\newcommand{\fst}[1]{\textcolor{eucfirst}{#1}}
\newcommand{\lst}[1]{\textcolor{eucnext}{#1}}
\newcommand{\lastletter}[1]{\underline{\mathmakebox[\widthof{$a$}]{#1}}}
\newcommand{\lo}[1]{\textcolor{eucnext}{\ensuremath{\mathbf{#1}}}}
\newcommand{\unbrokenlink}[2]{\ifhmode\unskip\hfil\penalty100\hfilneg\ \fi\mbox{\href{#1}{\urlstyle{same}\nolinkurl{#2}}}}
\newcommand{\doi}[1]{\unbrokenlink{https://doi.org/#1}{doi:#1}}
\newcommand{\hdl}[1]{\unbrokenlink{https://hdl.handle.net/#1}{hdl:#1}}

\newcommand{\Per}{\operatorname{Per}}
 
\makeatletter
\newskip\thmt@savedskip
\let\thmt@orig@storecounters\thmt@rst@storecounters
\def\thmt@rst@storecounters#1{%
  \ifvmode\thmt@savedskip\lastskip\else\thmt@savedskip\z@\fi
  \ifdim\thmt@savedskip=\z@\else\vskip-\thmt@savedskip\fi
  \thmt@orig@storecounters{#1}%
  \ifdim\thmt@savedskip=\z@\else\vskip\thmt@savedskip\fi}
\makeatother

\newtheorem{theorem}{Theorem}
\newtheorem{lemma}{Lemma}[section]

\crefname{claim}{Claim}{Claims}
\AddToHook{env/claim/after}{%
  \AddToHookNext{env/proof/begin}{}}
\theoremstyle{definition}
\newtheorem{definition}[lemma]{Definition}
\newtheorem{example}{Example}[section]

\crefname{example}{Example}{Examples}
\AddToHook{env/example/begin}{\pushQED{\qed}}
\AddToHook{env/example/end}{\popQED}

\setlist[enumerate]{label=(\alph*),ref=(\alph*)}
\newlist{inlist}{enumerate*}{1}
\setlist[inlist]{label=(\alph*),ref=(\alph*),itemjoin={\ }}

\knowledge{notion}
 | \Euclid

\knowledge{notion}
 | \Run

\knowledge{notion}
 | word equation
 | word equations

\knowledge{notion}
 | length constraint
 | length constraints

\knowledge{notion}
 | solution
 | solutions

\knowledge{notion}
 | morphism
 | morphisms

\knowledge{notion}
 | WELC-definable

\knowledge{notion}
 | step
 | steps

\knowledge{notion}
 | run
 | runs

\knowledge{notion}
 | positive conjunctive

\knowledge{notion}
 | positive

\knowledge{notion}
 | \Euclid-definable

\knowledge{notion}
 | period
 | periods
 | Periods

\knowledge{notion}
 | quotient
 | quotients

\knowledge{notion}
 | witness
 | witnesses

\knowledge{notion}
 | sparsity
 | sparse

\knowledge{notion}
 | sparse divisibility

\title{Undecidability of word equations with length constraints\\ via a ternary Euclidean algorithm}
\author{Alessio Mansutti\\ {\small IMDEA Software Institute, Madrid, Spain}
  \and Mikhail Starchak\\ {\small MPI-SWS, Saarbr\"ucken, Germany}}
\date{\vspace{-2em}}

\begin{document}
\maketitle

\begin{abstract}
  Li~\cite{Li26} and Gambhir~\cite{Gam26} recently announced that satisfiability of word equations with length constraints is undecidable.
  We give an alternative proof that aims to be more intuitive and not reliant on computer calculations.
  It has three steps:
  \begin{enumerate}
    \item We consider a ``Euclidean algorithm'' \Euclid{} that, given a triple $\vv$ of positive integers, repeatedly subtracts the smallest entry from the other two until an entry becomes zero (ties are broken by choosing the leftmost minimum).
          We define $\Run(\vv,h)$ as the predicate that holds exactly when \Euclid{} returns $(h,0,0)$ on input~$\vv$.
    \item Following Castelli, Mignosi and Restivo~\cite{CMR99}, we show that \Run{} is the length abstraction of a word equation with length constraints, over an alphabet of at least two symbols.
    \item We show that existential Presburger arithmetic ($\exists$PA) extended by \Run{} defines multiplication.
          We first prove a general result on undecidability of $\exists$PA expanded with the ordinary divisibility predicate and a sparse divisibility predicate,
          which restricts the quotient to an infinite sparse set~$\Lambda$.
          Taking $\Lambda$ to be the set of Tribonacci numbers, we then define both predicates using \Run{}.
  \end{enumerate}
\end{abstract}

\medskip
\begingroup\small\noindent
\begin{tikzpicture}
  \node[draw, dashed, inner sep=6pt, text width=\linewidth-12.8pt, align=justify] {%
    \textbf{Disclaimer.}
    This project started by querying Claude (Opus 5.5) and Codex (Astra 6) in order to understand the main tricks used in the proof announced by~Li~\cite{Li26}. Unfortunately, this interaction gave us little insight, as the proof in~\cite{Li26} relies heavily on computer calculations (e.g., to find suitable matrices when encoding multiplication). 
    We therefore set out to find a natural proof of undecidability, which ultimately led to these notes.
    Our aim is to provide a concise reference that helps readers understand and explain to others why word equations with length constraints is undecidable.

    \smallskip

    Apart from the exposition, which is our choice, our contributions are \textit{(i)} the introduction of the Euclidean algorithm \Euclid and reachability predicate \Run{} as a middle point between word equations and arithmetic,
    \textit{(ii)} the idea of adapting the study of periods by Castelli, Mignosi and Restivo 
    when encoding \Run{} with word equations with length constraints, and \textit{(iii)} a proof that \Run{} defines multiplication that involves matrices based on the 
    Tribonacci recurrence relation, instead of matrices found by computer calculation. The remaining proofs were developed  
    in interaction with Claude~and~Codex.

    \smallskip

    Gambhir announced~\cite{Gam26} while we were working on this text. Like~\cite{Li26}, that paper also looks AI generated. Since we already had enough ``mathematics~2.0'' in our hands,
    we decided to work independently of it.};
\end{tikzpicture}
\endgroup

\section{Overview}\label{sec:result}

Throughout these notes, we fix a finite alphabet $\Sigma$ of at least two letters, and a countable set $\X$ of variables. Let $\N$ (resp.~$\N_+$) be the natural numbers including (resp.~excluding) zero.
We write $\interval{x}{y}\coloneqq\{i\in\Z:x\le i\le y\}$.
For $\vv\in\Z^3$, $\vv_i$ is its $i$th entry, $\norm{\vv}\coloneqq\sum_i\abs{\vv_i}$ and $\ve\coloneqq(1,1,1)$.

\begin{definition}\label{def:word-equation}
  \AP A \intro{word equation} (WE) is an equality $U=V$ with $U,V\in(\Sigma\cup\X)^*$.
\end{definition}

\begin{definition}\label{def:length-constraint}
  \AP A \intro{length constraint} (LC) is an equality $\tau=\tau'$ or an inequality $\tau\leq\tau'$, where $\tau$ and $\tau'$ are linear terms in the lengths $\abs{X}$, $X\in\X$, with integer coefficients and integer constants.
\end{definition}

We consider finite systems of \kl{word equations} with \kl{length constraints}.

\begin{definition}\label{def:solution}
  \AP A map $\eta\colon\X\to\Sigma^*$ is a \intro{solution} of a system $S$ whenever:
  \begin{inlist}
    \item in every \kl{word equation} of $S$, replacing each occurrence of each variable $X$ by $\eta(X)$ gives the same word on both sides, and
    \item every \kl{length constraint} of $S$ holds when each $\abs{X}$ is replaced by $\abs{\eta(X)}$.
  \end{inlist}
\end{definition}

\begin{definition}\label{def:welc-definable}
  \AP A relation $R\subseteq\N^k$ is \intro{WELC-definable} if there exist a system $S$ and variables $X_1,\dots,X_k\in\X$ such that
  $R=\{(\abs{\eta(X_1)},\dots,\abs{\eta(X_k)}):\eta\text{ is a \kl{solution} of }S\}$.
\end{definition}

\begin{example}\label{ex:divisibility}
  The divisibility relation $({}\cdot{} \mid {}\cdot{}) \coloneqq \{(x,y)\in\N_+\times\N:x\text{ divides }y\}$ is \kl{WELC-definable}. 
  For two distinct letters $a,b\in\Sigma$, consider the system $S$ given by 
  \[
    (Fb=bF)\land(YFa=FaY)\land(\abs{F}=\abs{X}-1).
  \]
  Consider a \kl{solution} $\eta$ of $S$. The \kl{length constraint} $\abs{F} = \abs{X}-1$ forces $x\coloneqq\abs{\eta(X)}\ge1$.
  Then, it is not difficult to see that $Fb=bF$ 
  is equivalent to $\eta(F) = b^{x-1}$, 
  and $YFa = FaY$ is equivalent to $\eta(Y) \in \{b^{x-1}a\}^*$.
  Therefore, $\eta(Y) = (b^{x-1}a)^k$ for some $k \in \N$, 
  and so $\abs{\eta(X)}$ divides $\abs{\eta(Y)}$.
\end{example}

\smallskip
\begin{theorem}\label{thm:main}
  Every recursively enumerable subset of $\N$ is
  \kl{WELC-definable}, hence the problem of deciding whether a system of \kl{word equations} with \kl{length constraints} has a solution is undecidable.
\end{theorem}
\medskip

Theorem~\ref{thm:main} requires an alphabet with at least two letters. Over a one-letter alphabet, a \kl{word equation} holds if and only if its two sides have the same
length, and so decidability of \kl{word equations} 
with \kl{length constraints} reduces to
integer linear programming, which is decidable.

\begin{wrapfigure}{r}{0.5\textwidth}
  \small\raggedright
  \textbf{procedure} $\Euclid(x,y,z)$:\\
  \quad\textbf{while} $\min(x,y,z)>0$:\\[.5\baselineskip]
  \qquad$(x,y,z)\gets
    \begin{cases}
      (x,y-x,z-x) & \textbf{if } x\le y\land x\le z \\
      (x-y,y,z-y) & \textbf{else if } y\le z        \\
      (x-z,y-z,z) & \textbf{otherwise}
    \end{cases}$\\[.5\baselineskip]
  \quad\textbf{return} $(x,y,z)$
\end{wrapfigure}
Our proof of Theorem~\ref{thm:main} revolves around a variant of the Euclidean algorithm for the GCD of two numbers,
denoted $\Euclid$ and shown on the right.
This algorithm takes as input triples $(x,y,z)\in\Np^3$.
At each iteration of the while loop (which we will refer to as a~\intro{step}) it subtracts the leftmost minimal entry from the other two entries.
The algorithm terminates as soon as the triple ceases to belong to $\Np^3$.
By the \intro{run} from $(x,y,z)$
we mean the sequence of triples
the algorithm visits when executed from $(x,y,z)$.
For example, the \kl{run} from $(4,6,7)$ is
$(\lo4,6,7)\to(4,\lo2,3)\to(2,2,\lo1)\to(\lo1,1,1)\to(1,0,0)$,
each binary relation over triples \mbox{$\vv\to\vu$} indicating a \kl{step} that subtracts the highlighted entry of~$\vv$, whereas the \kl{run} from $(5,6,8)$ is \mbox{$(\lo5,6,8)\to(5,\lo1,3)\to(4,\lo1,2)\to(3,\lo1,1)\to(2,1,0)$}.

We are interested in the following reachability predicate over the \kl{runs} of \Euclid.

\begin{definition}\label{def:euclid}
  \AP The reachability predicate \intro{\Run}{} is the set of all $(\vv,g) \in \N_+^3 \times \N_+$
  for which the \kl{run} of \Euclid
  from the triple $\vv$ ends at $(g,0,0)$.
  We define $\Run(\vv) \coloneqq \exists g\, \Run(\vv,g)$.
\end{definition}

For instance, the \kl{runs} above show that $\Run((4,6,7),1)$ holds, and $\Run((5,6,8),g)$ fails for every~$g$.
Note that if $\Run(\vv,g)$ holds, then the last step of the \kl{run}
from $\vv$ is $(g,g,g) \to (g,0,0)$.

The algorithm~\Euclid{} is, up to the order of the entries, the algorithm studied by Castelli, Mignosi and Restivo~\cite{CMR99}, 
and by Arnoux and Starosta~\cite[Section~6.1]{AS13} (albeit over the nonnegative real numbers).
While Castelli, Mignosi and Restivo do not define~\kl{\Run} directly, they already consider the triples~$\vv$ satisfying $\Run(\vv)$; see the notion of \emph{homogeneous} triple in~\cite[Definition~3.1]{CMR99}.
Their interest in~\Euclid{} comes from the study of periods of finite words.
For a word~$w$, we write $\abs{w}$ for its length and $w[i]$ for its letter at position~$i$, where positions start at~$0$.

\begin{definition}\label{def:period}
  A word $w$ has \intro{period} $q\ge1$ if $w[i]= w[i+q]$ whenever $0\le i<i+q<\abs{w}$.
  In~particular, every $q\ge\abs{w}$ is a \kl{period} of~$w$.
  We write $\Per(w)$ for the set of \kl{periods} of~$w$.
\end{definition}

\begin{example}\label{ex:period-several}
  The condition $w[i]=w[i+q]$ says that every letter of $w$ after the first $q$ letters equals the letter $q$ positions before it.
  The word $cbcbcbcb$ has the \kl{periods} $2$, $4$ and~$6$:
  \[
    \fst{cb}\,\lst{cb\,cb\,cb}\text{ for }q=2,\qquad
    \fst{cbcb}\,\lst{cbcb}\text{ for }q=4,\qquad
    \fst{cbcbcb}\,\lst{cb}\text{ for }q=6.
  \]
  It does not have \kl{period} $1$, $3$, $5$ or~$7$: for these~$q$ the orange word starts with~$b$, as in $\fst{cbc}\lst{bcbcb}$.
  Every $q\ge8$ is a \kl{period} of this word by Definition~\ref{def:period}, so $\Per(cbcbcbcb)=\{2,4,6,8,9,10,\dots\}$.
\end{example}

Castelli, Mignosi and Restivo show that
words with three periods follow the steps
of~\Euclid{}: if a word $w$ has the periods $p$, $q$ and~$r$, where $p<q,r$ and $p\le\abs{w}$,
then removing the last $p$ letters of $w$ leaves a word with the periods~$p$, $q-p$ and $r-p$~\cite[Lemma~2.1 and the proof of Theorem~4.2]{CMR99}.
In Section~\ref{sec:definable}, we will rely on this idea to show that~\kl{\Run} is expressible with \kl{word equations} with \kl{length constraints}.

\begin{example}\label{ex:period}
  Let $u\coloneqq cbcacbc$.
  The words $ua$, $ub$ and $uc$ have the \kl{periods} $4$, $6$ and~$7$.
  Removing the last $4$ letters of $u$ leaves $cbc$, and the words $cbca$, $cbcb$ and $cbcc$ have the \kl{periods} $4$, $2$ and~$3$:
  \[
    \begin{alignedat}{2}
      \Per(\fst{cbca}\lst{cbc}\lastletter{\lst{a}}) & = \{4,8,9,\dots\} & \qquad\qquad \Per(\fst{cbc}\lastletter{\fst{a}}) & = \{4,5,6,\dots\} \\
      \Per(\fst{cbcacb}\lst{c}\lastletter{\lst{b}}) & = \{6,8,9,\dots\} & \Per(\fst{cb}\lst{c}\lastletter{\lst{b}})        & = \{2,4,5,\dots\} \\
      \Per(\fst{cbcacbc}\lastletter{\lst{c}})       & = \{7,8,9,\dots\} & \Per(\fst{cbc}\lastletter{\lst{c}})              & = \{3,4,5,\dots\}
    \end{alignedat}
  \]
  This is the first \kl{step} $(4,6,7)\to(4,2,3)$ of the \kl{run} of \Euclid{} shown above.
\end{example}

\begin{restatable}{proposition}{PropRunDefinable}\label{prop:run-definable}
  The relation $\Run$ is \kl{WELC-definable}.
\end{restatable}

Proposition~\ref{prop:run-definable} gives us half of the proof of Theorem~\ref{thm:main}. The other half consists in showing that every recursively enumerable set is defined by a positive conjunctive formula of existential Presburger arithmetic extended by \Run{}.

\begin{definition}\label{def:epa}
  \AP \emph{Existential Presburger arithmetic with \kl{\Run}{}} is the existential theory of the structure~$(\N,0,1,+,\Run,\le)$.
  Its atomic formulas are linear equations and inequalities with integer coefficients, and formulas
  $\Run((\tau_1,\tau_2,\tau_3),\tau_4)$ with linear terms $\tau_i$ with coefficients in~$\N$.
  We write~\EPAR{} to denote this theory.
\end{definition}

\begin{definition}\label{def:positive-conjunctive}
  A first-order formula is \intro{positive conjunctive} if it has the form $\exists y_1\dots\exists y_\ell\,\varphi$, where $\varphi$ is a conjunction of atomic formulas, none of them negated.
\end{definition}

\begin{definition}\label{def:run-definable}
  A relation $R\subseteq\N^k$ is \intro{\Euclid-definable} if there is a \kl{positive conjunctive} formula $\varphi(x_1,\dots,x_k)$ of \EPAR{} such that $R=\{(n_1,\dots,n_k)\in\N^k:\varphi(n_1,\dots,n_k)\text{ holds}\}$.
\end{definition}

\begin{example}\label{ex:euc-div}
  The formula $\varphi(x,y) \coloneqq {x \geq 1} \land {\Run((x,y+x,y+x),x)}$ 
  shows that the divisibility relation~$x\mid y$ is \kl{\Euclid-definable}.
  Indeed, let $x\ge1$ and $y\in\N$.
  The \kl{run} from $(x,y+x,y+x)$ repeatedly subtracts $x$ from the last two entries until it reaches a triple $(x,r,r)$ with $0\le r<x$.
  If $r=0$, then $x$ divides $y$, and $\Run((x,y+x,y+x),x)$ holds.
  Otherwise, the \kl{run} ends at $(x-r,r,0)$ for $r \neq 0$, $x$ does not divide $y$, and $\Run((x,y+x,y+x),x)$ does not hold.
\end{example}

\begin{restatable}{theorem}{ThmArith}\label{thm:arith}
  Every recursively enumerable subset of $\N$ is \kl{\Euclid-definable}.
  In particular, the satisfiability problem for~\EPAR{} is undecidable.
\end{restatable}

The proof of~\Cref{thm:arith} has two parts.
We first expand existential Presburger arithmetic by ordinary divisibility~$x \mid y$ and \kl{sparse divisibility}~$x \mid_\Lambda y$.
Here $\Lambda$ is an infinite subset of $\N$ satisfying a \kl{sparsity} condition strictly weaker than that of Semenov~\cite[Section~3]{Sem79}.
The relation $x \mid_\Lambda y$ holds exactly when $x$ is positive and $y = q \cdot x$ for some $q \in \Lambda$.
We show that multiplication is definable by a \kl{positive conjunctive} formula in every such expansion.

In the second part of the proof, we show that the \kl{sparse divisibility}~$\mid_\Lambda$ is \kl{\Euclid-definable} when $\Lambda$ is the set of the Tribonacci numbers. Together with ordinary divisibility (\Cref{ex:euc-div}), this implies that multiplication is definable. The second statement in
\Cref{thm:arith} follows trivially from the DPRM theorem~\cite{Mat70}, 
i.e., the undecidability of solving polynomial equations over~$\N$.

\begin{proof}[Proof of Theorem~\ref{thm:main}]
  Follows directly from~\Cref{thm:arith},~\Cref{prop:run-definable},
  and the fact that all functions and relations in $(\N,0,1,+,\leq)$
  are \kl{WELC-definable} (using \kl{length constraints} only),
  and that \kl{WELC-definable} relations are closed under intersection and projection.
\end{proof}

\section{Proof of Proposition~\ref{prop:run-definable}: \texorpdfstring{\Run}{R\_Euc3} is WELC-definable}\label{sec:definable}

For simplicity of the presentation, 
for most of the section we assume the alphabet $\Sigma$ 
to contain three distinct letters $a,b,c$. 
This assumption is only required in~\Cref{lem:periods-one,lem:periods,lem:run-three}, and will be lifted in~\Cref{lem:binary}.
Also for simplicity, we index the entries of triples of non-negative integers by $a,b,c$ instead of $1,2,3$, e.g., writing $\vp_b$ 
for the second entry in $\vp \in \Np^3$.

To prove that \Run{} is \kl{WELC-definable}, we first characterize it in terms of \kl{periods} of words.
This is convenient because \kl{periods} are expressible by \kl{word equations} with \kl{length constraints}: a word $W$ has \kl{period} $q$ if and only if $WB=AW$ for some words $A,B$ with $\abs{A}=\abs{B}=q$ (see~\Cref{lem:words}\ref{lem:words-period} for a proof).
The core of the characterization is given in Lemma~\ref{lem:periods-one}: for every $\vp\in\Np^3$, $\Run(\vp,1)$ holds if and only if there is a word $u$ of length $(\vp_a+\vp_b+\vp_c-3)/2$ such that $ua$, $ub$ and $uc$ have the \kl{periods} $\vp_a$, $\vp_b$ and $\vp_c$, respectively.
Lemma~\ref{lem:periods} extends this criterion to $\Run(\vp,h)$ for every $h\ge1$.
Lemma~\ref{lem:run-three} then expresses the criterion by \kl{word equations} with \kl{length constraints}, which shows that \Run{} is \kl{WELC-definable}.
Finally, Lemma~\ref{lem:binary} gives Proposition~\ref{prop:run-definable} also for alphabets with two letters.

\subsection{Runs of \Euclid{} and words with three periods}

For every triple $\vp\in\Np^3$ satisfying~$\Run(\vp,1)$,
Castelli, Mignosi and Restivo~\cite[Remark~5.2 and the proof of Theorem~5.3]{CMR99} construct a word~$u$ of length $(\norm{\vp}-3)/2$ with \kl{periods} $\vp_a$, $\vp_b$ and~$\vp_c$.
Their argument was refined by~Justin~\cite[Lemma~2.1 and the proof of Theorem~2.2]{Jus00}, which shows that one can choose $u$ so that $ua$, $ub$ and $uc$ have \kl{periods} $\vp_a$, $\vp_b$ and~$\vp_c$, respectively.
We give a short, self-contained proof of Justin's result, and show that it is in fact a characterization: if such a word $u$ exists, then $\Run(\vp,1)$ holds.

The main idea behind the proof is already illustrated in
Example~\ref{ex:period}. There, 
we start with a word $u$ such that $ua$, $ub$ and $uc$ have \kl{periods} $4$, $6$ and~$7$, respectively, 
and by removing the last $4$ letters of $u$ we obtain a word $u'$ such that $u'a$, $u'b$ and $u'c$ have \kl{periods} $4$, $2$ and~$3$.
The next~\Cref{lem:remove} formalizes this change in~\kl{periods} when shortening a word.
Its proof adapts the argument of Castelli, Mignosi and Restivo~\cite[Lemma~2.1]{CMR99}.

\begin{lemma}\label{lem:remove}
  Let $u\in\Sigma^*$ have \kl{period} $k\le\abs{u}$, and let $u=u's$ with $\abs{s}=k$.
  Then for every letter $y\in\Sigma$ we have
    $\{q\in\Per(uy):q>k\}=\{r+k:r\in\Per(u'y)\}$.
\end{lemma}

\begin{proof}
  Let $n\coloneqq\abs{u}$.
  Since $u$ has \kl{period}~$k$, $u'$ is also its suffix of length $n-k$.
  So $u=tu'$ for a word $t$ of length $k$, and for every letter~$y$ we have the equalities
  \begin{equation*}
    uy=u'sy=tu'y.
  \end{equation*}
  In Example~\ref{ex:period}, $k=4$ and $u=cbc\lst{acbc}=\fst{cbca}cbc$, where $u'=cbc$, $s=\lst{acbc}$ and $t=\fst{cbca}$;
  the three rows of this example show the equality of the statement of the lemma for $y=a$, $b$ and~$c$.

  Now let $q=r+k$ for some integer $r\ge1$.
  By the definition of a \kl{period}, we need to show that $(uy)[i]=(uy)[i+q]$ for $0\le i<i+q\leq n$
  iff $(u'y)[i]=(u'y)[i+r]$ for $0\le i<i+r\leq n-k$.
  Since $\abs{uy}=\abs{u'y}+k$ and $q=r+k$, we have $i+q\le n$ iff $i+r\le n-k$, so both conditions concern the same~$i$, and it suffices to show that $(uy)[i]=(u'y)[i]$ and $(uy)[i+q]=(u'y)[i+r]$ for each such~$i$.
  Indeed, we have the following:
  \begin{itemize}[leftmargin=*]
    \item the position $i\le n-q<n-k$ lies in the prefix $u'$ of $uy=u'sy$, so $(uy)[i]=(u'y)[i]$;
    \item the position $i+q\ge q>k$ lies in the suffix $u'y$ of $uy=tu'y$,
          and therefore $(uy)[i+q]=(u'y)[i+q-k]=(u'y)[i+r]$.\qedhere
  \end{itemize}
\end{proof}

At the end of Example~\ref{ex:period} we observed that shortening $u$ to $u'$ corresponds exactly to the \kl{step} $(4,6,7)\to(4,2,3)$ of~\Euclid{}.
We now make this correspondence precise.

\begin{definition}\label{def:witness}
  \AP For $\vp\in\Np^3$ and $n\in\N$, an $n$-\intro{witness} for~$\vp$ is a word $u$ of length $n$ such that
  for each $x\in\{a,b,c\}$ the word $ux$ has \kl{period}~$\vp_x$.
\end{definition}

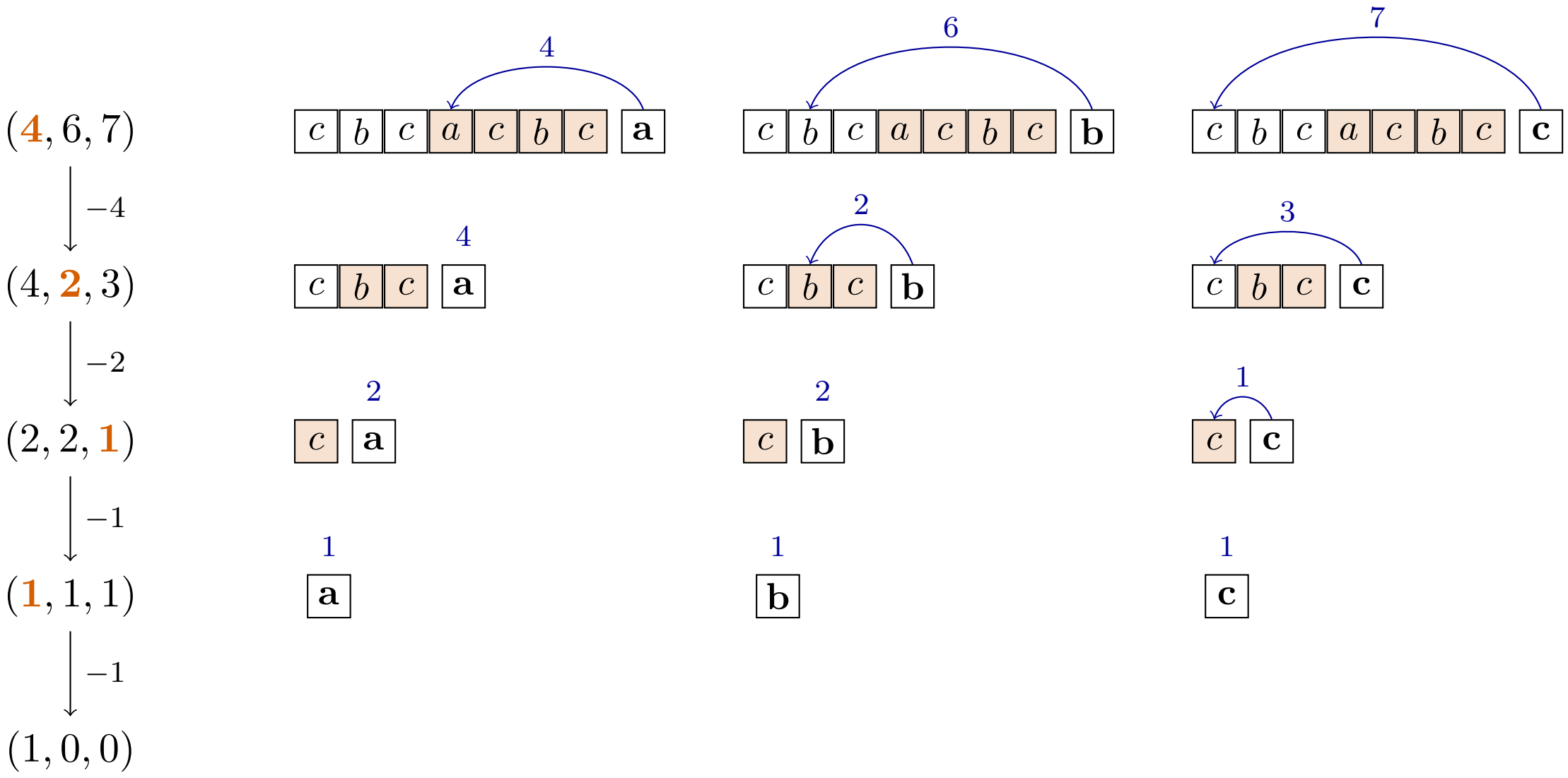
\begin{figure}[t]
  \centering
  \begin{tikzpicture}[cell/.style={draw,minimum size=4mm,inner sep=0pt,font=\small},cut/.style={fill=eucnext!18},per/.style={blue!60!black,font=\scriptsize},x=1cm,y=1cm]
    \node (t0) at (-2.3,-0.00) {$(\lo{4},6,7)$};
    \node[cell] (w000) at (0.00,-0.00) {$c$};
    \node[cell] (w001) at (0.42,-0.00) {$b$};
    \node[cell] (w002) at (0.84,-0.00) {$c$};
    \node[cell,cut] (w003) at (1.26,-0.00) {$a$};
    \node[cell,cut] (w004) at (1.68,-0.00) {$c$};
    \node[cell,cut] (w005) at (2.10,-0.00) {$b$};
    \node[cell,cut] (w006) at (2.52,-0.00) {$c$};
    \node[cell] (w007) at (3.06,-0.00) {$\mathbf{a}$};
    \draw[per,->] (w007.north) to[out=110,in=70,looseness=0.8] node[midway,above=-1pt] {$4$} (w003.north);
    \node[cell] (w010) at (4.20,-0.00) {$c$};
    \node[cell] (w011) at (4.62,-0.00) {$b$};
    \node[cell] (w012) at (5.04,-0.00) {$c$};
    \node[cell,cut] (w013) at (5.46,-0.00) {$a$};
    \node[cell,cut] (w014) at (5.88,-0.00) {$c$};
    \node[cell,cut] (w015) at (6.30,-0.00) {$b$};
    \node[cell,cut] (w016) at (6.72,-0.00) {$c$};
    \node[cell] (w017) at (7.26,-0.00) {$\mathbf{b}$};
    \draw[per,->] (w017.north) to[out=110,in=70,looseness=0.8] node[midway,above=-1pt] {$6$} (w011.north);
    \node[cell] (w020) at (8.40,-0.00) {$c$};
    \node[cell] (w021) at (8.82,-0.00) {$b$};
    \node[cell] (w022) at (9.24,-0.00) {$c$};
    \node[cell,cut] (w023) at (9.66,-0.00) {$a$};
    \node[cell,cut] (w024) at (10.08,-0.00) {$c$};
    \node[cell,cut] (w025) at (10.50,-0.00) {$b$};
    \node[cell,cut] (w026) at (10.92,-0.00) {$c$};
    \node[cell] (w027) at (11.46,-0.00) {$\mathbf{c}$};
    \draw[per,->] (w027.north) to[out=110,in=70,looseness=0.8] node[midway,above=-1pt] {$7$} (w020.north);
    \node (t1) at (-2.3,-1.45) {$(4,\lo{2},3)$};
    \node[cell] (w100) at (0.00,-1.45) {$c$};
    \node[cell,cut] (w101) at (0.42,-1.45) {$b$};
    \node[cell,cut] (w102) at (0.84,-1.45) {$c$};
    \node[cell] (w103) at (1.38,-1.45) {$\mathbf{a}$};
    \node[per,above=1pt] at (w103.north) {$4$};
    \node[cell] (w110) at (4.20,-1.45) {$c$};
    \node[cell,cut] (w111) at (4.62,-1.45) {$b$};
    \node[cell,cut] (w112) at (5.04,-1.45) {$c$};
    \node[cell] (w113) at (5.58,-1.45) {$\mathbf{b}$};
    \draw[per,->] (w113.north) to[out=110,in=70,looseness=1.4] node[midway,above=-1pt] {$2$} (w111.north);
    \node[cell] (w120) at (8.40,-1.45) {$c$};
    \node[cell,cut] (w121) at (8.82,-1.45) {$b$};
    \node[cell,cut] (w122) at (9.24,-1.45) {$c$};
    \node[cell] (w123) at (9.78,-1.45) {$\mathbf{c}$};
    \draw[per,->] (w123.north) to[out=110,in=70,looseness=0.8] node[midway,above=-1pt] {$3$} (w120.north);
    \node (t2) at (-2.3,-2.90) {$(2,2,\lo{1})$};
    \node[cell,cut] (w200) at (0.00,-2.90) {$c$};
    \node[cell] (w201) at (0.54,-2.90) {$\mathbf{a}$};
    \node[per,above=1pt] at (w201.north) {$2$};
    \node[cell,cut] (w210) at (4.20,-2.90) {$c$};
    \node[cell] (w211) at (4.74,-2.90) {$\mathbf{b}$};
    \node[per,above=1pt] at (w211.north) {$2$};
    \node[cell,cut] (w220) at (8.40,-2.90) {$c$};
    \node[cell] (w221) at (8.94,-2.90) {$\mathbf{c}$};
    \draw[per,->] (w221.north) to[out=110,in=70,looseness=1.4] node[midway,above=-1pt] {$1$} (w220.north);
    \node (t3) at (-2.3,-4.35) {$(\lo{1},1,1)$};
    \node[cell] (w300) at (0.12,-4.35) {$\mathbf{a}$};
    \node[per,above=1pt] at (w300.north) {$1$};
    \node[cell] (w310) at (4.32,-4.35) {$\mathbf{b}$};
    \node[per,above=1pt] at (w310.north) {$1$};
    \node[cell] (w320) at (8.52,-4.35) {$\mathbf{c}$};
    \node[per,above=1pt] at (w320.north) {$1$};
    \node (t4) at (-2.3,-5.80) {$(1,0,0)$};
    \draw[->] (t0) -- node[right,font=\scriptsize] {$-4$} (t1);
    \draw[->] (t1) -- node[right,font=\scriptsize] {$-2$} (t2);
    \draw[->] (t2) -- node[right,font=\scriptsize] {$-1$} (t3);
    \draw[->] (t3) -- node[right,font=\scriptsize] {$-1$} (t4);
  \end{tikzpicture}
  \caption{The column on the \textit{left} shows the run of \Euclid{} from $(4,6,7)$.
    On the \textit{right}, the first two rows show the words from Example~\ref{ex:period}.
    The next two rows continue the example with $u=c$ and $u=\varepsilon$.
    The number above $ux$ is its period~$\vp_x$ from Lemma~\ref{lem:periods-one}.
    If $\vp_x<\abs{ux}$, an arc joins the last letter to the same letter $\vp_x$ positions earlier.}
  \label{fig:euclid}
\end{figure}

\begin{lemma}\label{lem:periods-one}
  Let $\vp\in\Np^3$ with $n\coloneqq(\norm{\vp}-3)/2\in\N$.
  Then $\Run(\vp,1)$ iff $\vp$ has an $n$-\kl{witness}.
\end{lemma}

Lemma~\ref{lem:periods-one} needs at least three different letters,
as we will see in the base case of its proof.

\begin{proof}
  The proof is by induction on~$\norm{\vp}$ and follows the \kl{run} from~$\vp$.
  \begin{itemize}[leftmargin=*]
    \item \emph{Base case: the smallest entry $\vp_x$ of $\vp$ occurs at least twice.}
          Let the \kl{step} from $\vp$ subtract $\vp_x$, and let $\vp_y=\vp_x$ with $y\ne x$
          (that is, $x$ and $y$ are different letters: every entry of $\vp$ has its own letter).
          If $\vp=\ve$, then $\Run(\ve,1)$ holds, and the empty word is a $0$-\kl{witness}.
          Let $\vp\ne\ve$.
          The \kl{step} from $\vp$ replaces $\vp_y$ by $\vp_y-\vp_x=0$, so it is the last \kl{step} of the \kl{run} from $\vp$, and it does not give $(1,0,0)$, since only the \kl{step} from $\ve$ does; hence $\Run(\vp,1)$ fails.
          There is no $n$-\kl{witness} for $\vp$ either: as $3\vp_x\le\norm{\vp}=2n+3$ and $n\ge1$, we have $\vp_x\le n$, and an $n$-\kl{witness} $u$ would have $u[n-\vp_x]=x$ and $u[n-\vp_x]=y$ by the \kl{periods} of $ux$ and~$uy$.
          This is impossible.

    \item \emph{Induction step: the smallest entry $\vp_x$ of $\vp$ occurs only once.}
          Then the \kl{step} from $\vp$ subtracts $\vp_x$ and gives $\vp'\in\Np^3$, that is, $\vp'_x=\vp_x$ and $\vp'_y=\vp_y-\vp_x$ for $y\ne x$.
          It is obvious that $\Run(\vp,1)$ iff $\Run(\vp',1)$.
          To apply the induction hypothesis to $\vp'$, note that $\norm{\vp'}=\norm{\vp}-2\vp_x$, so
          \[
            (\norm{\vp'}-3)/2=(\norm{\vp}-2\vp_x-3)/2=n-\vp_x\eqqcolon n',
          \]
          which is in~$\N$ as $\vp'\in\Np^3$.
          By the induction hypothesis, $\Run(\vp',1)$ iff $\vp'$ has an $n'$-\kl{witness}, so it remains to show that
          $(\vp\text{ has an $n$-\kl{witness}})\iff(\vp'\text{ has an $n'$-\kl{witness}})$.
          \begin{itemize}[leftmargin=2.8em]
            \item[($\Rightarrow$)] Let $u$ be an $n$-\kl{witness} for~$\vp$. Let $u'$ be $u$ without its last $\vp_x$ letters, a word of length~$n'$.
                  The last letter of $ux$ is at position $n=n'+\vp_x$.
                  Since $ux$ has \kl{period}~$\vp_x$, its letter at position $n'$ is also~$x$, so the first $n'+1$ letters of $ux$ form the word $u'x$; this prefix of $ux$ has \kl{period}~$\vp_x=\vp'_x$.
                  For $y\ne x$, we apply Lemma~\ref{lem:remove} with $k=\vp_x$: the word $u$ is a prefix of $ux$, so it has \kl{period}~$\vp_x$, and $\vp_x\le n$.
                  As $\vp_y=\vp'_y+\vp_x$ is a \kl{period} of $uy$ greater than~$\vp_x$, the lemma says that $\vp'_y$ is a \kl{period} of~$u'y$.
            \item[($\Leftarrow$)] Let $u'$ be an $n'$-\kl{witness} for~$\vp'$.
                  We append $\vp_x$ letters to~$u'$:
                  \[
                    u\coloneqq
                    \begin{cases}
                      u'\,x^{\vp_x-n'}\,u' & \text{if }n'<\vp_x,                                                               \\
                      u'\,x\,t             & \text{if }n'\ge\vp_x, \text{where $t$ is the suffix of $u'$ of length $\vp_x-1$.}
                    \end{cases}
                  \]
                  For instance, $x=c$, $\vp_x=5$ and $u'=aba$ give $u=aba\lst{ccaba}$, and $x=a$, $\vp_x=4$ and $u'=cbcacbc$ give $u=cbcacbc\lst{acbc}$.
                  Now $u$ has length $n=n'+\vp_x$, and $u'$ is $u$ without its last $\vp_x$ letters.
                  By construction, $ux$ has \kl{period}~$\vp_x$.
                  To see that $u$ is an $n$-\kl{witness} for~$\vp$, it remains to consider $y\ne x$.
                  As in ($\Rightarrow$), Lemma~\ref{lem:remove} applies with $k=\vp_x$; as $\vp'_y$ is a \kl{period} of~$u'y$, it says that $\vp'_y+\vp_x=\vp_y$ is a \kl{period} of~$uy$.
          \end{itemize}
          Figure~\ref{fig:euclid} shows these \kl{witnesses} along the \kl{run} from $(4,6,7)$: each row arises from the row above by removing the shaded letters of~$u$, and the row above from it by extending $u'x$.\qedhere
  \end{itemize}
\end{proof}

We now extend the characterization in~\Cref{lem:periods-one}
to $\Run(\vp,h)$ for every integer $h\ge1$.

\begin{lemma}\label{lem:periods}
  Let $\vp\in\Np^3$ and $h\ge1$.
  Assume that $h$ divides each $\vp_x$ and that $n\coloneqq(\norm{\vp}-3h)/2$ is in $\N$ and divisible by~$h$.
  Then $\Run(\vp,h)$ holds if and only if there is a word $u$ of length $n$
  such that for each $x\in\{a,b,c\}$, the word $ux^h$ has \kl{period} $\vp_x$.
\end{lemma}

\begin{proof}
  The \kl{run} from $\vp$ is the \kl{run} from $\vp/h$ with every triple multiplied by~$h$, so $\Run(\vp,h)$ iff $\Run(\vp/h,1)$.
  By Lemma~\ref{lem:periods-one} for $\vp/h$, where $(\norm{\vp/h}-3)/2=n/h$, we have $\Run(\vp/h,1)$  iff $\vp/h$ has an $(n/h)$-\kl{witness}.
  Therefore, it remains to show that ($\vp/h$ has an $(n/h)$-\kl{witness}) $\iff$ (some word $u$ of length $n$ makes $ux^h$ have \kl{period}~$\vp_x$ for each $x\in\{a,b,c\}$).
  \begin{itemize}[leftmargin=2.8em]
    \item[($\Rightarrow$)] Let $v$ be an $(n/h)$-\kl{witness} for~$\vp/h$ and $u\coloneqq v[0]^h\,v[1]^h\cdots v[n/h-1]^h$.
          Then $ux^h$ is $vx$ with each letter repeated $h$~times, that is, $(ux^h)[kh+r]=(vx)[k]$ for all $k\le n/h$ and $r<h$.
          Since $vx$ has \kl{period}~$\vp_x/h$, we get
          \[ (ux^h)[kh+r]=(vx)[k]=(vx)[k+\vp_x/h]=(ux^h)[kh+r+\vp_x]\quad\text{if }k+\vp_x/h\le n/h. \]
          Therefore, $ux^h$ has \kl{period}~$\vp_x$ for each $x\in\{a,b,c\}$.
          For example, for $h=2$ the $7$-\kl{witness} \mbox{$v=cbcacbc$} for $(4,6,7)$ in Figure~\ref{fig:euclid} gives $u=\fst{c}\lst{c}\fst{b}\lst{b}\fst{c}\lst{c}\fst{a}\lst{a}\fst{c}\lst{c}\fst{b}\lst{b}\fst{c}\lst{c}$ for $\vp=(8,12,14)$, with the two copies $\fst{cbcacbc}$ and $\lst{cbcacbc}$ of~$v$, and $ua^2=(\fst{c}\lst{c}\fst{b}\lst{b}\fst{c}\lst{c}\fst{a}\lst{a})^2$ has \kl{period}~$8$.
    \item[($\Leftarrow$)] Let $u$ be a word of length $n$ such that $ux^h$ has \kl{period}~$\vp_x$ for each $x\in\{a,b,c\}$,
          and let $v\coloneqq u[0]\,u[h]\cdots u[n-h]$, i.e., the letters of $u$ at the positions divisible by~$h$.
          Then we have \mbox{$(vx)[k]=(ux^h)[kh]$} for all $k\le n/h$.
          Since $h$ divides $\vp_x$, we get
          \[ (vx)[k]=(ux^h)[kh]=(ux^h)[kh+\vp_x]=(vx)[k+\vp_x/h]\quad\text{if }k+\vp_x/h\le n/h, \]
          so $vx$ has \kl{period}~$\vp_x/h$ for each $x\in\{a,b,c\}$, and $v$ is an $(n/h)$-\kl{witness} for~$\vp/h$.\qedhere
  \end{itemize}
\end{proof}

\subsection{Encoding \texorpdfstring{\Run}{R\_Euc3} in word equations with length constraints}

We are now ready to define \Run{} with a system of \kl{word equations} with \kl{length constraints}.
\Cref{lem:words} gives a small toolbox of \kl{word equations} for expressing powers and \kl{periods} of words.
\Cref{lem:run-three} encodes the conditions in~\Cref{lem:periods} as \kl{word equations} with \kl{length constraints}.

\begin{lemma}\label{lem:words}
  Let $X,W$ be words, $x\in\Sigma$, $h,q\ge1$ and $G\coloneqq b^{h-1}a$.
  \begin{inlist}
    \item\label{lem:words-letter} $Xx=xX$ iff $X\in x^*$.
    \item\label{lem:words-G} $XG=GX$ iff $X\in G^*$.
    \item\label{lem:words-period} $WB=AW$ for some $A,B \in \Sigma^q$
    if and only if $W$ has \kl{period}~$q$.
  \end{inlist}
\end{lemma}

\begin{proof}
  \textit{Item~\ref{lem:words-letter}.}
  If $X\in x^*$, then $Xx=xX$.
  The converse follows by a simple induction on $\abs{X}$.

  \textit{Item~\ref{lem:words-G}.}
  If $X\in G^*$, then $XG=GX$.
  Conversely, let $XG=GX$.
  If $\abs{X}\ge h$, then $X=GX'$ for a word $X'$, and $X'G=GX'$, so $X'\in G^*$ by induction on~$\abs{X}$.
  If $0<\abs{X}<h$, then $X$ is a prefix of $G$, so $X\in b^+$, and a suffix of~$G$, so it ends with~$a$, a contradiction.

  \textit{Item~\ref{lem:words-period}.}
  If $WB=AW$, then $W[i+q]=W[i]$ for $i+q<\abs{W}$.
  Conversely, let $W$ have \kl{period}~$q$.
  If $q\le\abs{W}$, let $A$ and $B$ be the prefix and the suffix of $W$ of length~$q$.
  As $W[j]=W[j\bmod q]$ for every~$j$, both $WB$ and $AW$ have the letter $W[i\bmod q]$ at each position~$i$.
  For instance, $W=cbcacbcb$ and $q=6$ give $A=\fst{cbcacb}$ and $B=\lst{cacbcb}$:
  \[
    WB=cbcacbcb\lst{cacbcb}=\fst{cbcacb}cbcacbcb=AW.
  \]
  If $q>\abs{W}$, then $A\coloneqq Wa^k$ and $B\coloneqq a^kW$ with $k\coloneqq q-\abs{W}$ satisfy $WB=Wa^kW=AW$.
\end{proof}

\begin{lemma}\label{lem:run-three}
  If $\Sigma$ contains three different letters $a,b,c$, then $\Run$ is \kl{WELC-definable}.
\end{lemma}

\begin{proof}
  The system $S$ below expresses the right-hand side of Lemma~\ref{lem:periods}, with $\vp_x=\abs{A_x}$ and $h=\abs{H_a}$; the variables $U$ and $D_x$ only make $h$ divide $\abs{U}=(\norm{\vp}-3h)/2$ and $\abs{D_x}=\vp_x$.
  Let system $S$ be composed of the \kl{word equations}
  \[
    (Fb=bF)\,\land\, (UFa=FaU)\,\land\bigwedge_{x\in\{a,b,c\}}\bigl(D_xFa=FaD_x\,\land\,H_xx=xH_x\,\land\, uH_xB_x=A_xuH_x \bigr)
  \]
  and the \kl{length constraints}
  \begin{align*}
    (\abs{F}=\abs{H_a}-1)\: & \land\:\bigwedge_{x\in\{a,b,c\}}\bigl(\abs{H_x}=\abs{H_a}\:\land\:1\le\abs{A_x}=\abs{B_x}=\abs{D_x}\bigr) \\
                            & \land\:(2\abs{u}=2\abs{U}=\abs{A_a}+\abs{A_b}+\abs{A_c}-3\abs{H_a}).
  \end{align*}
  We show that $\Run=\{(\abs{\eta(A_a)},\abs{\eta(A_b)},\abs{\eta(A_c)},\abs{\eta(H_a)}):\eta\text{ is a \kl{solution} of }S\}$.
  Let $\vp_x\coloneqq\abs{A_x}$ and $h\coloneqq\abs{H_a}$; so $\vp\in\Np^3$ and $h\ge1$.
  By Lemma~\ref{lem:words}, the system $S$ gives:
  \begin{alignat*}{2}
    Fb=bF,\ \abs{F}=h-1                         & \implies F=b^{h-1}                         & \qquad & \text{by Lemma~\ref{lem:words}\ref{lem:words-letter},} \\
    H_xx=xH_x,\ \abs{H_x}=h                     & \implies H_x=x^h                           &        & \text{by Lemma~\ref{lem:words}\ref{lem:words-letter},} \\
    UFa=FaU,\ D_xFa=FaD_x                       & \implies U,D_x\in(b^{h-1}a)^*              &        & \text{by Lemma~\ref{lem:words}\ref{lem:words-G},}      \\
    uH_xB_x=A_xuH_x,\ \abs{A_x}=\abs{B_x}=\vp_x & \implies ux^h\text{ has \kl{period} }\vp_x &        & \text{by Lemma~\ref{lem:words}\ref{lem:words-period}.}
  \end{alignat*}
  Every word in the language $(b^{h-1}a)^*$ has length divisible by~$h$, and the \kl{length constraints} give $\abs{D_x}=\abs{A_x}=\vp_x$ and $\abs{U}=\abs{u}=(\norm{\vp}-3h)/2$.
  So $h$ divides $\vp_x$ and $(\norm{\vp}-3h)/2$.
  By Lemma~\ref{lem:periods}, $\Run(\vp,h)$ holds.

  Conversely, assume $\Run(\vp,h)$.
  Then the \kl{run} from $\vp$ reaches $(h,h,h)$.
  A \kl{step} that subtracts $\vv_x$ from the two other entries of $\vv$ keeps $\vv_x$.
  So if $h$ divides all entries after the \kl{step}, it divides all entries before it, and the \kl{step} decreases the sum of the entries by $2\vv_x\in2h\N$.
  Going back along the \kl{run} from $(h,h,h)$ to $\vp$, we get that $h$ divides each $\vp_x$ and $\norm{\vp}-3h\in2h\N$, so $n\coloneqq(\norm{\vp}-3h)/2$ is in~$\N$ and divisible by~$h$.
  By Lemma~\ref{lem:periods}, there is a word $u$ of length $n$ such that $ux^h$ has \kl{period}~$\vp_x$ for each letter~$x$.
  Then $F\coloneqq b^{h-1}$, $H_x\coloneqq x^h$, $D_x\coloneqq(b^{h-1}a)^{\vp_x/h}$, $U\coloneqq(b^{h-1}a)^{n/h}$ and $A_x,B_x$ from Lemma~\ref{lem:words}\ref{lem:words-period} form a \kl{solution}.
\end{proof}

To complete the proof of~\Cref{prop:run-definable}, it remains to pass from a three-letter alphabet to a binary one.
We regard the following lemma as folklore, but include a proof because we could not find a published statement of it.

\begin{lemma}\label{lem:binary}
  There is an algorithm that, given a system $S$ of \kl{word equations} with \kl{length constraints} over $\{a,b,c\}$ defining $R\subseteq\N^k$,
  computes a system over $\{0,1\}$ defining $R$.
\end{lemma}

\begin{proof}
  \AP Let $A=\{a,b,c\}$ and $B=\{00,01,10,11\}$.
  Recall that a \intro{morphism} $f$ on finite words is a function satisfying $f(\varepsilon)=\varepsilon$ and $f(uv)=f(u)f(v)$ for all words $u,v$ in its domain.
  It is uniquely defined by the values given to the letters of the alphabet.
  Define the \kl{morphisms} $e\colon A^*\to B^*$ and $d\colon B^*\to A^*$ by
  \[
    e(a) \coloneqq 00,\quad e(b) \coloneqq  01,\quad e(c) \coloneqq 10,\qquad
    d(00) \coloneqq d(11) \coloneqq a, \quad d(01) \coloneqq b, \quad d(10) \coloneqq c.
  \]

  For each variable $X$ occurring in $S$, take a fresh variable $X'$. In $S$,
  \begin{inlist}[label=\textit{(\roman*)},ref=\textit{(\roman*)}]
    \item\label{lem:binary-equations}replace each side $U$ of a \kl{word equation} by $U'$ via $x\mapsto e(x)$ for $x\in A$ and $X\mapsto X'$, and
    \item\label{lem:binary-lengths}add the \kl{length constraint} $\abs{X'}=2\abs{X}$ for each of these variables~$X$.
  \end{inlist}
  Let $S'$ be the resulting system, which we see as over the alphabet $\{0,1\}$ (and not over the alphabet $B$).

  We show how to compute a \kl{solution} $\eta'$ of $S'$ from a \kl{solution} $\eta$ of $S$ and conversely.
  In both directions, $\abs{\eta(X)}=\abs{\eta'(X)}$ for every variable $X$ of $S$; 
  and so $S'$ defines $R$.

  Given a \kl{solution} $\eta$ of $S$, set $\eta'(X') \coloneqq e(\eta(X))$ and $\eta'(X) \coloneqq 0^{\abs{\eta(X)}}$.
  Since $e$ doubles lengths, $\eta'$ satisfies the \kl{length constraints} added by~\ref{lem:binary-lengths}.
  Since $e$ preserves concatenation, \ref{lem:binary-equations} gives $\eta'(U')=e(\eta(U))$ for every side $U$ of a \kl{word equation} of~$S$.
  So, $\eta'$ satisfies the \kl{word equations} of~$S'$.
  The \kl{length constraints} of $S'$ that do not come from~\ref{lem:binary-lengths} already occur in $S$, and $\eta'$ satisfies them because $\abs{\eta'(X)}=\abs{\eta(X)}$ for every variable $X$ occurring in~$S$.
  Hence, $\eta'$ is a \kl{solution} of~$S'$.

  Conversely, let $\eta'$ be a \kl{solution} of $S'$.
  By~\ref{lem:binary-lengths}, every $\eta'(X')$ belongs to $B^*$.
  Set $\eta(X) \coloneqq d(\eta'(X'))$.
  From~\ref{lem:binary-equations} 
  together with the fact that $d$ preserves concatenation on $B^*$ and $d(e(x))=x$ for every letter $x$, 
  we get $\eta(U)=d(\eta'(U'))$, i.e., $\eta$ satisfies the \kl{word equations} of $S$. 
  Moreover, $\abs{\eta'(X)}=\abs{\eta'(X')}/2=\abs{\eta(X)}$, so $\eta$ also satisfies all \kl{length constraints} of~$S$.
\end{proof}

\PropRunDefinable*

\begin{proof}
  If $\Sigma$ contains three letters, this is Lemma~\ref{lem:run-three}.
  Otherwise $\Sigma$ has exactly two letters, and the result follows by applying Lemma~\ref{lem:run-three} to the alphabet $\{a,b,c\}$, and then Lemma~\ref{lem:binary}.
\end{proof}

\section{Proof of Theorem~\ref{thm:arith}: defining multiplication}\label{sec:growth}

In this section, we show that multiplication is \kl{\Euclid-definable}, obtaining~\Cref{thm:arith} by the theorem of Davis, Putnam, Robinson and Matiyasevich (the~DPRM theorem)~\cite{Mat70}.

Following Kosovskii~\cite{Kos77} and Lipshitz~\cite{Lip81}, we first show that multiplication is definable in the expansion of existential Presburger arithmetic by the ordinary divisibility~$\mid$ and a \kl{sparse divisibility}~$\mid_\Lambda$, where $\Lambda\subseteq\N$ is an infinite \kl{sparse} set.
Ordinary divisibility is \kl{\Euclid-definable} by \Cref{ex:euc-div}.
For $\mid_\Lambda$, we take for $\Lambda$ the set of the Tribonacci numbers $3,5,9,17,\dots$.
They are related to \Euclid{} in the same way as the Fibonacci numbers are related to the subtractive Euclidean algorithm for the GCD of two numbers.
Let $M\in\N^{3\times3}$ be the companion matrix of $x^3-x^2-x-1$, the characteristic polynomial of the Tribonacci recurrence.
The core of the section is \Cref{lem:orbit}: among the matrices that commute with~$M$, it characterizes those of the form $gM^n$ by three \kl{\Run}{} constraints.
\Cref{lem:lambda} then derives from it that $\mid_\Lambda$ is \kl{\Euclid-definable}.

\subsection{From sparse divisibility to multiplication}
Existential Presburger arithmetic with divisibility (\EPAD{}) is the existential theory of
the structure~$(\N,0,1,+,\mid,\leq)$.
Kosovskii~\cite[Lemma~2]{Kos77} and Lipshitz~\cite[Proposition~2]{Lip81} showed how to encode bounded multiplication
in \EPAD{} with a fixed number of variables (see also~\cite[Example~3.4.1]{Star22}).
We adapt their construction to give sufficient conditions
under which ordinary multiplication is definable in an expansion of \EPAD{}.

To be more precise,
fix an \emph{infinite} set $\Lambda \subseteq \N$,
and let $\mid_\Lambda$ be the binary relation given by
\[
  x \mid_\Lambda y \iff \text{$x \geq 1$ and $y = x \cdot q$ for some $q \in \Lambda$},
\]
that is, $\mid_\Lambda$ is a divisibility relation in which the \intro{quotient} $q$ is restricted to $\Lambda$.
We show that the existential theory of~$(\N,0,1,+,\mid\,,\mid_\Lambda\,,\leq)$
encodes multiplication as soon as the following holds:
\begin{equation}
  \tag{\intro{sparsity}}
  \text{there exists $B\in\Np$ such that  for every $m\in\Np$, $\abs{\Lambda\cap\interval{m}{2m}}\le B$.}
\end{equation}

\AP We call $\Lambda$ \kl{sparse} whenever it satisfies the \kl{sparsity} condition. Then, we call $\mid_\Lambda$ the \intro{sparse divisibility} with \kl{quotient} set~$\Lambda$.
We note in passing that every set that is sparse in the sense of Semenov~\cite[Section~3]{Sem79} satisfies \kl{sparsity}, but not vice versa.

We show that \kl{sparse divisibility} $\mid_\Lambda$ defines scaling by $\Lambda$.

\begin{lemma}\label{lem:restricted-product}
  Let $\Lambda\subseteq\N$ be \kl{sparse} with bound $B$. For all $x,k,y\in\N$,
  \[
    k\in\Lambda\ \land\ y=xk
    \quad\Longleftrightarrow\quad
    \bigwedge\nolimits_{i=B}^{2B} (x+i)\mid_\Lambda (y+ik).
  \]
\end{lemma}

\begin{proof}
  The forward implication follows from $y+ik=(x+i)k$.
  Conversely, suppose that the $B+1$ divisibilities on the right-hand side hold. Their \kl{quotients} are
  \[
    q_i \coloneqq \frac{y+ik}{x+i}=k+\frac{y-xk}{x+i}\in\Lambda
    \qquad(B\le i\le2B).
  \]
  Suppose, towards a contradiction, that $y\ne xk$. Then these \kl{quotients} are pairwise distinct and positive.
  For $B\le i\le j\le2B$, we have $j\le2i$, so
  \[
    1\le\frac{y+jk}{y+ik}\le2
    \qquad\text{and}\qquad
    1\le\frac{x+j}{x+i}\le2.
  \]
  Hence $\frac12\le q_j/q_i\le2$.
  Let $m:=\min_i q_i$. Then, $1 \leq \frac{q_j}{m} \leq 2$ for every ${j\in\interval{B}{2B}}$,
  and therefore $q_B,\dots,q_{2B}$ are $B+1$ distinct elements of $\Lambda\cap\interval{m}{2m}$. This contradicts~\kl{sparsity}.
  Therefore $y=xk$, and every $q_i$ equals $k$, so $k\in\Lambda$.
\end{proof}

Write $M_\Lambda(x,k,y)$ for the conjunction in the right-hand side of \Cref{lem:restricted-product}.
Since $\Lambda$ is infinite, we can choose $k\in\Lambda$ as large as needed, and apply Lipshitz's trick to obtain multiplication.

\begin{lemma}\label{lem:mult}
  Let $\Lambda\subseteq\N$ be infinite and \kl{sparse}, and let $\mathcal S$ be an expansion of ${(\N,0,1,+,\le)}$ by relations.
  If the relations~$\mid$ and~$\mid_\Lambda$ are definable in $\mathcal S$ by \kl{positive conjunctive} formulas, then so is the graph of multiplication.
\end{lemma}

\begin{proof}
  We claim that for $x,y,z\in\N$,
  \[
    z=xy\quad\Longleftrightarrow\quad
    \exists k,u\ \begin{aligned}[t]
      \bigl( & x<k\land y<k\land z<k\land M_\Lambda(y,k,u)           \\
             & {}\land (k+x)\mid(u+z)\land (k+x+1)\mid(u+y+z)\bigr).
    \end{aligned}
  \]
  If $z=xy$, choose $k\in\Lambda$ larger than $x,y,z$, and set $u=yk$.
  Then $M_\Lambda(y,k,u)$ holds by \Cref{lem:restricted-product}, and both ordinary divisions have \kl{quotient}~$y$.
  Conversely, \Cref{lem:restricted-product} gives $u=yk$, and therefore
  \[
    (u+z)-(k+x)y=(u+y+z)-(k+x+1)y=z-xy.
  \]
  Because of the two ordinary divisions in the right-hand side, both $k+x$ and $k+x+1$ divide $z-xy$.
  The integers $k+x$ and $k+x+1$ are consecutive, hence coprime
  and so $z = xy + i \cdot (k+x)(k+x+1)$ for some $i \in \Z$.
  But $0\le xy < k^2$ and $0 \le z < k$, hence $\abs{z-xy}<k^2\le(k+x)(k+x+1)$.
  It follows that $i = 0$, and thus $z=xy$.
\end{proof}

\begin{example}\label{ex:buchi-senger}
  In attempts to prove undecidability of \kl{word equations} with \kl{length constraints}
  by resorting to arithmetic, B\"uchi and Senger~\cite{BB88} considered the function
  $P: (x,n)\mapsto x\cdot 2^n$ and showed that multiplication is existentially
  definable in the structure $(\N,0,1,+,P,\leq)$.
  To recover this result, take $\Lambda\coloneqq\{2^n:n\in\N\}$.
  This set is \kl{sparse} with bound $B=2$. Then we have
  \[
    x\mid y \iff x\ge1\land\exists t\ \bigl(P(t,x)-t=P(1,y)-1\bigr),
    \qquad
    x\mid_\Lambda y \iff x\ge1\land\exists n\ \bigl(P(x,n)=y\bigr).
  \]
  For the first definition, when $x\ge1$ we have:
  $\exists t\, \bigl((2^x-1) t=2^y-1\bigr)\iff 2^x-1\mid 2^y-1\iff x\mid y$. The second definition is instead immediate.
  Then, undecidability follows by~\Cref{lem:mult}.
\end{example}

\subsection{Undecidability of existential Presburger with~\Euclid{}}
By~\Cref{lem:mult}, to conclude the proof of~\Cref{thm:arith}
it suffices to define ordinary divisibility $\mid$ and \kl{sparse divisibility} $\mid_\Lambda$
by \kl{positive conjunctive} formulas of existential Presburger arithmetic with~\Euclid{},
for some infinite \kl{sparse} set~$\Lambda$.
We have already seen in~\Cref{ex:euc-div} that the formula $\Run((h,x+h,x+h),h)$ encodes divisibility,
so we only need to focus on \kl{sparse divisibility}, whose encoding is instead quite involved.

As a preliminary step, we discuss a few simple properties of $\Euclid{}$.
Throughout the section, by \intro{positive} we mean a vector with entries in~$\N_+$.
For $i \in \{1,2,3\}$, define $\rho_i \colon \Z^3 \to \Z^3$
as the map that adds entry $i$ to the other two entries.
Formally, we have
\[
  \rho_1 \coloneqq \begin{pmatrix}1&0&0\\1&1&0\\1&0&1\end{pmatrix},\quad
  \rho_2 \coloneqq P\rho_1P^{-1},\quad
  \rho_3 \coloneqq P\rho_2P^{-1},\quad
  \text{where }
  P \coloneqq \begin{pmatrix}0&0&1\\1&0&0\\0&1&0\end{pmatrix}.
\]
Clearly, $P\rho_i=\rho_{i+1}P$ (with indices read cyclically ``modulo $3$'') and $P \ve = \ve$.
For a word $w=i_1\cdots i_\ell$ over the alphabet $\{1,2,3\}$, let $\rho_w\coloneqq\rho_{i_1}\circ\cdots\circ\rho_{i_\ell}$, where $\rho_\varepsilon$ is the identity function.
The map $\rho_w$ mimics \kl{runs} of \Euclid{}: for example, the \kl{run} from $(4,6,7)$ reaches $(1,1,1)$ by subtracting the first entry, then the second, then the third, and we have $(4,6,7) = \rho_{123}(1,1,1)$.

\begin{lemma}\label{lem:steps}
  Let $\vv\in\Np^3$ and $g\ge1$.
  \begin{enumerate}
    \item\label{lem:euclid-step} The \kl{step} from $\vv$ gives a \kl{positive} triple iff $\vv=\rho_i\vu$ for some $i$ and $\vu\in\Np^3$; then it gives~$\vu$.
    \item\label{lem:euclid-word} $\Run(\vv,g)$ holds if and only if $\vv=g\rho_w\ve$ for some word~$w \in \{1,2,3\}^*$.
  \end{enumerate}
\end{lemma}

\begin{proof}
  \emph{Item~\ref{lem:euclid-step}.} If $\vv_i$ is smaller than the two others, the \kl{step} gives $\vu\coloneqq\rho_i^{-1}\vv$, with the entries $\vv_i$ and $\vv_j-\vv_i>0$ for $j\ne i$; if the smallest entry occurs at least twice, it gives a~$0$.
  Conversely, if $\vv=\rho_i\vu$ with $\vu\in\Np^3$, then $\vv_j=\vu_j+\vu_i>\vv_i$ for $j\ne i$.

  \emph{Item~\ref{lem:euclid-word}.} By \ref{lem:euclid-step}, the \kl{run} from $\rho_i\vv$ is $\rho_i\vv$ followed by that from $\vv$, and a single \kl{step} ends at $(g,0,0)$ if and only if it starts at~$g\ve$; use induction on the length of the \kl{run}.
\end{proof}

To encode the \kl{sparse divisibility}, we want to single out (using linear inequalities and $\Run$)
an infinite set of words $w$ for which a linear combination of the
entries of $\rho_w \ve$ takes a \kl{sparse} set of values.
We can find this set by drawing an analogy with the subtractive Euclidean algorithm for the GCD of two numbers.
As discussed in~\cite[pp.~320--321]{Cha01},
in that algorithm one can undo successive subtractions by iterating the map $(a,b)\mapsto(a+b,a)$. Starting from $(1,1)$, this iteration produces the Fibonacci numbers.
Similarly, for \Euclid{}, we can iterate the map $M \colon (a,b,c)\mapsto(c,a+c,b+c)$ from $(1,1,1)$. Summing the entries of these vectors gives rise
to the Tribonacci numbers $\Lambda \coloneqq \{s_n:n\in\N\}=\{3,5,9,17,31,\dots\}$, where
\[
  s_0=3,\qquad s_1=5,\qquad s_2=9,\qquad s_n=s_{n-1}+s_{n-2}+s_{n-3}\quad(n\ge3).
\]
The set~$\Lambda$ is infinite and \kl{sparse} with bound $B = 2$. Indeed, ${s_{n+2}=s_{n+1}+s_n+s_{n-1}>2s_n}$ for $n\ge1$.
Thus every interval $\interval{m}{2m}$ with $m\ge1$ contains at most two elements of $\Lambda$. (In fact, both the Fibonacci and Tribonacci numbers are sparse in the sense of Semenov~\cite[Section~3]{Sem79}.)

The map $M$ first rotates the entries of a triple one place to the right
and then adds the new first entry to each of the other two.
In matrix form, we have
\[
  M=\rho_1P=\begin{pmatrix}0&0&1\\1&0&1\\0&1&1\end{pmatrix},\qquad
  M^{-1}=\begin{pmatrix}-1&1&0\\-1&0&1\\1&0&0\end{pmatrix}.
\]
It is not difficult to see that $\Lambda=\{\norm{M^n\ve}:n\in\N\}$, that is, $\norm{M^n\ve}=s_n$ for every $n\in\N$.
Indeed, the characteristic polynomial of $M$ is $\det(xI-M)= x^3-x^2-x-1$.
Then, by the \mbox{Cayley--Hamilton} theorem $M^3=M^2+M+I$, and so
$M^n\ve=M^{n-1}\ve+M^{n-2}\ve+M^{n-3}\ve$ for all $n\ge3$.
All entries are nonnegative, so summing the entries on each side shows that $\norm{M^n\ve}$ satisfies the same recurrence as $s_n$.
Since $\norm{\ve}=3=s_0$, $\norm{M\ve}=5=s_1$ and $\norm{M^2\ve}=9=s_2$, it follows that $\norm{M^n\ve}=s_n$ for every $n\in\N$. The next lemma shows a basic property of $M$.

\begin{lemma}\label{lem:rho}
  Let $\vv\in\Np^3$, $g\ge1$ and $i\in\{1,2,3\}$. Then
  \[
    \Run(\rho_i\vv,g)\iff\Run(\vv,g)\iff\Run(M\vv,g).
  \]
\end{lemma}

\begin{proof}
  The first equivalence follows from Lemma~\ref{lem:steps}\ref{lem:euclid-step}.
  For the second equivalence, from the definition of $M$ and the first equivalence we get $\Run(M\vv,g)\iff\Run(P\vv,g)$.
  Then, by Lemma~\ref{lem:steps}\ref{lem:euclid-word}, $\Run(\vv,g)$ holds iff \mbox{$\vv=g\rho_{i_1}\cdots\rho_{i_\ell}\ve$} for some $i_1,\dots,i_\ell\in\{1,2,3\}$,
  and we obtain
  \[
    P\vv=g\,P\rho_{i_1}\cdots\rho_{i_\ell}\ve=g\,\rho_{i_1+1}\cdots\rho_{i_\ell+1}P\ve=g\,\rho_{i_1+1}\cdots\rho_{i_\ell+1}\ve.
  \]
  By Lemma~\ref{lem:steps}\ref{lem:euclid-word}, such $i_1,\dots,i_\ell$ exist if and only if $\Run(P\vv,g)$ holds.
\end{proof}

For $g\ge1$, we have $g\mid_\Lambda y$ if and only if $y=g\norm{M^n\ve}$ for some $n\in\N$.
To encode \kl{sparse divisibility}, it suffices to recognize matrices $C=gM^n$ by a \kl{positive conjunctive} formula in $10$ free variables, one for $g$ and one for each of the nine entries of $C\in\N^{3\times3}$. We can then encode
$y=g\norm{M^n\ve}$ by requiring the entries of $C$ to sum to $y$, since $\norm{C\ve}=g\norm{M^n\ve}$.
Every such matrix satisfies $CM=MC$, a linear system,
and so what is left is to use the predicates \kl{\Run} to
single out, among all the matrices that commute with $M$,
those of the form $gM^n$. The overall idea is to recognize these matrices inductively, by ``undoing'' one multiplication by $M$ at a time.
The difficult part is establishing
that $M^{-1}C$ satisfies the same \kl{\Run} constraints as $C$, so that we will be able to perform the induction step.

The next~\Cref{lem:basic}\ref{lem:basic-undo} gives a condition on a single triple~$\vv$ under which we can pass from $\Run(\vv,h)$ to $\Run(M^{-1}\vv,h)$.
It relies on the following matrix $D$, which is used by Arnoux and Starosta~\cite[proof of Proposition~9, p.~20]{AS13}
to relate a version of~\Euclid over the real numbers to an extension of the map associated to the Rauzy gasket.
\[
  D=\begin{pmatrix}-1&1&1\\1&-1&1\\1&1&-1\end{pmatrix},\qquad
  D\begin{pmatrix}x\\y\\z\end{pmatrix}
  =\begin{pmatrix}y+z-x\\z+x-y\\x+y-z\end{pmatrix}.
\]
Each row and each column of $D$ sums to $1$, so $D\ve=\ve$ and $D$ preserves the sum of the entries of a triple.
For $i\in\{1,2,3\}$, the transpose $\rho_i^\intercal$ of $\rho_i$ is the map
that replaces entry $i$ by the sum of all three entries and leaves the other two entries unchanged.
The matrix $D\rho_i$ differs from the symmetric matrix $D$ only in the diagonal entry at position $(i,i)$,
which is $1$ in place of $-1$.
Hence $D\rho_i=(D\rho_i)^\intercal=\rho_i^\intercal D$.

\begin{lemma}\label{lem:basic}
  Let $h\ge1$ and let $\vv$ be a \kl{positive} triple with $\Run(\vv,h)$. Then:
  \begin{inlist}
    \item\label{lem:basic-pos}$D\vv$ is \kl{positive};
    \item\label{lem:basic-one}if $\vv\ne h\ve$, then (exactly) one entry of $D\vv$ exceeds the sum of the other two;
    \item\label{lem:basic-undo}if the first entry of $D\vv$ exceeds the sum of the other two, then $\Run(M^{-1}\vv,h)$.
  \end{inlist}
\end{lemma}

\begin{proof}
  \emph{Item~\ref{lem:basic-pos}.}
  By Lemma~\ref{lem:steps}\ref{lem:euclid-word}, $\vv=h\rho_w\ve$ for some $w=i_1\cdots i_\ell\in\{1,2,3\}^*$.
  Then, by definition of $\rho_i^\intercal$, the vector $D\vv=h\rho_{i_1}^\intercal\cdots\rho_{i_\ell}^\intercal\ve$ is \kl{positive}.

  \emph{Item~\ref{lem:basic-one}.}
  In this case $w$ is nonempty.
  The outermost factor $\rho_{i_1}^\intercal$ replaces entry $i_1$ of a \kl{positive} triple by the sum of all three entries.
  So, entry $i_1$ alone exceeds the sum of the other two.

  \emph{Item~\ref{lem:basic-undo}.}
  By Lemma~\ref{lem:steps}\ref{lem:euclid-word}, to show $\Run(M^{-1}\vv,h)$ we need a word $w'$ with $M^{-1}\vv=h\rho_{w'}\ve$.
  If the first entry of $D\vv$ exceeds the sum of the other two, then $\vv\ne h\ve$ since $D\ve=\ve$.
  The argument in Item~\ref{lem:basic-one} gives $i_1=1$, so $\vv=h\rho_1\rho_{i_2}\cdots\rho_{i_\ell}\ve$.
  Since $P^{-1}\rho_i=\rho_{i-1}P^{-1}$, we obtain
  \[
    M^{-1}\vv=P^{-1}\rho_1^{-1}\vv=h\,P^{-1}\rho_{i_2}\cdots\rho_{i_\ell}\ve=h\,\rho_{i_2-1}\cdots\rho_{i_\ell-1}P^{-1}\ve=h\,\rho_{i_2-1}\cdots\rho_{i_\ell-1}\ve.\qedhere
  \]
\end{proof}

The next example explains how we can use \kl{\Run} to recognize powers of $M$ among all matrices that commute with $M$.
The formal argument is given in~\Cref{lem:orbit}.

\begin{example}\label{ex:orbit}

  Since $M=\rho_1P$, $P\rho_i=\rho_{i+1}P$ and $P\ve=\ve$, we obtain $M^n\ve$ from $\ve$ by applying the composition $\rho_{j_1}\rho_{j_2}\cdots\rho_{j_n}$, where $j_k = 1 + ((k-1) \bmod 3)$.
  That is, by Lemma~\ref{lem:steps}, a \kl{positive} triple $\vv$ equals $gM^n\ve$ exactly when
  the \kl{run} from $\vv$ reaches $g\ve$ by subtracting the first entry, then the second, then the third,
  then the first again, and so on.
  Let us informally call this the ``cyclic order''.
  For instance, take $g=1$ and consider the following two \kl{runs}:
  \[
    \begin{tikzpicture}[x=2.2cm,y=.42cm,baseline=(e.base),inner sep=2pt,>=to]
      \node (a0) at (0,1) {$(\lo4,6,7)$};
      \node (a1) at (1,1) {$(4,\lo2,3)$};
      \node (a2) at (2,1) {$(2,2,\lo1)$};
      \node (b0) at (0,-1) {$(\lo1,4,4)$};
      \node (b1) at (1,-1) {$(\lo1,3,3)$};
      \node (b2) at (2,-1) {$(\lo1,2,2)$};
      \node (e) at (3,0) {$(\lo1,1,1)$};
      \node (f) at (4,0) {$(1,0,0)$};
      \draw[->] (a0) -- (a1);
      \draw[->] (a1) -- (a2);
      \draw[->] (b0) -- (b1);
      \draw[->] (b1) -- (b2);
      \draw[->] (a2) -- (e);
      \draw[->] (b2) -- (e);
      \draw[->] (e) -- (f);
    \end{tikzpicture}
  \]
  Both \kl{runs} reach $\ve$, so $\Run((4,6,7),1)$ and $\Run((1,4,4),1)$ hold.
  Only the \kl{run} from $(4,6,7)=M^3\ve$ follows the cyclic order.
  The \kl{run} from $(1,4,4)$ subtracts the first entry at every \kl{step}, so $(1,4,4)$ cannot be of the form $M^n\ve$.
  Observe that $C = -2I+3M$ commutes with $M$ and satisfies $C\ve = (1,4,4)$.\footnote{More generally, $C$ commutes with $M$ if and only if it is of the form $C = xI + yM + zM^2$ for $(x,y,z) \in \Z^3$.}
  Thus, even when $C$ commutes with $M$, the condition $\Run(C\ve,1)$ alone does not distinguish between these two triples.

  \begingroup
  \parshape 5
  0pt .57\linewidth 0pt .57\linewidth 0pt .57\linewidth 0pt .57\linewidth
  0pt \linewidth
  \noindent\makebox[0pt][l]{\makebox[\linewidth][r]{%
      \raisebox{-.45\baselineskip}[0pt][0pt]{\small
        $\begin{array}[t]{c|c|c|c}
            \vv     & D\vv    & M^{-1}\vv & D(M^{-1}\vv) \\ \hline
            (4,6,7) & (9,5,3) & (2,3,4)   & (5,3,1)      \\
            (1,4,4) & (7,1,1) & (3,3,1)   & (1,1,5)
          \end{array}$}}}%
  We can use $D$ to detect the first departure from the cyclic order.
  Recall that $M^{-1}$ subtracts the first entry from the other two and then rotates the triple one place to the left.
  Thus the next entry to subtract in the cyclic order moves to the first position.
  In both rows of the accompanying table, the first entry of $D\vv$ exceeds the sum of the other two.
  By \Cref{lem:basic}\ref{lem:basic-undo}, we can undo $M$ once starting from either $(4,6,7)$ or $(1,4,4)$,
  obtaining $(2,3,4)$ and $(3,3,1)$, respectively.
  In the last column, the vector $(5,3,1)$ passes the same test, so we can undo $M$ twice starting from $(4,6,7)$.
  The vector $(1,1,5)$ fails the test, and indeed applying $M^{-2}$ to $(1,4,4)$ gives the non\kl{positive} vector $(0,-2,3)$.
  \par\endgroup

  The problem with the test described above is that it can fail arbitrarily late: exactly as $(1,4,4)$ only failed the test after undoing $M$ once, for $M^3(1,4,4)$ the test fails only after undoing $M$ four times.
  Since we cannot just undo $M$ a fixed number of times, we need to find an inductive argument. As we mentioned after~\Cref{lem:rho}, we look for a set of triples $\vu$ satisfying $\Run(\vu)$ and such that, for a matrix $C$ that commutes with $M$, the constraints $\Run(C\vu)$ \textit{(i)}~allow us to undo $M$ once and \textit{(ii)}~continue to hold after undoing $M$ (i.e., these constraints also hold for $C' = M^{-1}C$).
  (Note that, by~\Cref{lem:rho}, requiring $\Run(\vu)$ ensures that the matrices $gM^n$ satisfy $\Run(C\vu)$.)
  Write $(a,b,c)\coloneqq DC\ve$, and assume $\Run(C\ve,g)$ and $C\ve\ne g\ve$.
  By \Cref{lem:basic}\ref{lem:basic-one} and~\ref{lem:basic-undo}, exactly one entry of $(a,b,c)$ exceeds the sum of the other two, and we can undo $M$ when this entry is $a$.
  So, let us seek two vectors $\vu$ and $\vu'$
  such that $\Run(C\vu)$ and $\Run(C\vu')$
  rule out $b>a+c$ and $c>a+b$.

  Let us try to rule out $c>a+b$. Instead of capturing $c \leq a + b$, 
  we encode the stronger constraints $c<2a$ and $c<2b$.
  Using the fact that $\Run(C\vu)$ and $\Run(C\vu')$ imply that $DC\vu$ and $DC\vu'$ are \kl{positive} (\Cref{lem:basic}\ref{lem:basic-pos}),
  we can satisfy these constraints by selecting $\vu$ and $\vu'$ in a way that makes $2b-c$ and $2a-c$ occur as entries of $DC\vu$ and $DC\vu'$.
  Undoing $M$ on $C$ shifts the entries of $(a,b,c)$ to the left, with $DM^{-1}C\ve$ starting with $b,c$ and $DM^{-2}C\ve$ starting with $c$.
  So we try $\vu \coloneqq 2\ve-M^{-1}\ve$ and $\vu' \coloneqq 2\ve-M^{-2}\ve$.
  Since $C$ commutes with $M$, a direct computation (see the proof of~\Cref{lem:orbit}) gives
  \[
    DC(2\ve-M^{-1}\ve)=(2a-b,\,2b-c,\,3c+b-a),\qquad
    DC(2\ve-M^{-2}\ve)=(2a-c,\,3b+c-a,\,a+2c-2b).
  \]
  The two vectors are $2\ve-M^{-1}\ve=(2,2,1)=\rho_3\ve$ and $2\ve-M^{-2}\ve=(2,1,2)=\rho_2\ve$.
  This means that $\Run(C\rho_3\ve)$ and $\Run(C\rho_2\ve)$ rule out $c>a+b$.
  Moreover, the last entry $a+2c-2b$ of $DC(2\ve-M^{-2}\ve)$ rules out $b>a+c$.
  This suggests that $\Run(C\ve,g)\land\Run(C\rho_2\ve)\land\Run(C\rho_3\ve)$ characterizes the matrices $C = gM^n$, which we formally prove in~\Cref{lem:orbit}.

  Let us try this formula on the previous matrix $C=-2I+3M$, for which $C\ve=(1,4,4)$. While we know that $\Run(C\ve,1)$ holds,
  we see that $\Run(C\rho_3\ve)$ fails, because
  $C\rho_3\ve=(-1,5,7)$ is not \kl{positive}.
  The test on $\rho_2\ve$ also rejects $C$: in this case the triple $C\rho_2\ve=(2,10,5)$ is \kl{positive}, but $DC\rho_2\ve=(13,-3,7)$ is not, so $\Run(C\rho_2\ve)$ fails by \Cref{lem:basic}\ref{lem:basic-pos}.
\end{example}

\begin{lemma}\label{lem:orbit}
  Let $C\in\Z^{3\times3}$ satisfy $CM=MC$, and let $g\ge1$. Then
  \[
    C=gM^n\text{ for some }n\in\N
    \quad\Longleftrightarrow\quad
    \Run(C\ve,g)\land\Run(C\rho_2\ve)\land\Run(C\rho_3\ve).
  \]
\end{lemma}

\begin{proof}
  For the forward implication, use \Cref{lem:rho} from $\Run(g\ve,g)$ to obtain $\Run(g\rho_i\ve,g)$ for $i \in \{2,3\}$.
  By~\Cref{lem:rho},
  applying $M$ repeatedly preserves all three constraints.%

  For the converse,
  assume $\Run(C\ve,g) \land \Run(C\rho_2\ve) \land \Run(C\rho_3\ve)$.
  We show that $C = gM^n$ for some $n \in \N$, by induction on~$\norm{C\ve}$.
  By Lemma~\ref{lem:steps}\ref{lem:euclid-word}, $C\ve=g\rho_w\ve$ for some $w$.
  Each $\rho_i$ strictly increases the entry sum on \kl{positive} triples, so $\norm{C\ve}\ge3g$, with equality holding if and only if $C\ve=g\ve$; our base case.
  \begin{itemize}[leftmargin=*]
    \item \emph{Base case: $\norm{C\ve}=3g$.}
          We have $C\ve=g\ve$.
          As $CM=MC$, the matrix $C$ also commutes with $M^{-1}$, so
          $C(M^{-j}\ve)=M^{-j}C\ve=gM^{-j}\ve$ for $j \in \{1,2\}$.
          Thus $C$ and $gI$ agree on $\ve$, $M^{-1}\ve=(0,0,1)$ and $M^{-2}\ve=(0,1,0)$.
          This is a basis of $\Q^3$,
          and by linearity $C = gI = gM^0$.

    \item \emph{Induction step: $\norm{C\ve}>3g$.}
          The induction hypothesis states that every $C'\in\Z^{3\times3}$ with
          $\norm{C'\ve}<\norm{C\ve}$, $C'M=MC'$ and
          $\Run(C'\ve,g)\land\Run(C'\rho_2\ve)\land\Run(C'\rho_3\ve)$
          satisfies $C'=gM^k$ for some $k\in\N$.
          We will apply it to $C'\coloneqq M^{-1}C$.

          Observe that it suffices to show that the first entry of $D\vv$ exceeds the sum of the other two,
          for each $\vv$ among $C\ve$, $C\rho_3\ve$ and $C\rho_2\ve$.
          Indeed, by~\Cref{lem:basic}\ref{lem:basic-undo}, these three inequalities imply the three \Run{} constraints for~$C'$.
          In particular, $\Run(C'\ve,g)$ implies that $C'\ve$ is \kl{positive}.
          Since $M$ strictly increases the sum of the entries of every \kl{positive} triple,
          we get $\norm{C'\ve}<\norm{MC'\ve}=\norm{C\ve}$.
          Moreover, $C'M=MC'$, because $CM=MC$.
          The induction hypothesis then gives $C'=gM^k$ for some $k\in\N$, that is, $C=gM^{k+1}$.

          Write $(a,b,c) \coloneqq DC\ve$,\
          $\vr \coloneqq DC\rho_3\ve$ and
          $\vect{s} \coloneqq DC\rho_2\ve$.
          All three triples are \kl{positive} by \Cref{lem:basic}\ref{lem:basic-pos}.
          We have $\rho_3\ve=(2,2,1)=2\ve-M^{-1}\ve$ and $\rho_2\ve=(2,1,2)=2\ve-M^{-2}\ve$.
          Applying $C$ and using the fact that it commutes with $M^{-1}$ gives
          \[
            C\rho_3\ve=2C\ve-M^{-1}C\ve,\qquad C\rho_2\ve=2C\ve-M^{-2}C\ve.
          \]
          Then, by applying $D$ we get
          $\vr = DC\rho_3\ve = D(2C\ve-M^{-1}C\ve) = 2(a,b,c)-DM^{-1}C\ve$,
          and similarly
          $\vect{s} = 2(a,b,c)-DM^{-2}C\ve$.
          Since $D\rho_1=\rho_1^\intercal D$ and $D$ commutes with $P$, we have
          \[
            DM=D\rho_1P=\rho_1^\intercal DP=\rho_1^\intercal PD.
          \]
          Multiplying both sides of $DM=\rho_1^\intercal PD$ by $M^{-1}$ on the right and $P^{-1}(\rho_1^\intercal)^{-1}$ on the left gives the first identity below (and applying it twice gives the second):
          \[
            DM^{-1}=P^{-1}(\rho_1^\intercal)^{-1}D,\qquad
            DM^{-2}=P^{-1}(\rho_1^\intercal)^{-1}DM^{-1}=\bigl(P^{-1}(\rho_1^\intercal)^{-1}\bigr)^2D.
          \]
          We use these identities to rewrite $DM^{-1}C\ve$ and $DM^{-2}C\ve$ in terms of $(a,b,c)$, obtaining:
          \[
            DM^{-1}C\ve=(b,c,a-b-c),\qquad
            DM^{-2}C\ve=(c,a-b-c,2b-a).
          \]
          Therefore, $\vr =(2a-b,2b-c,3c+b-a)$
          and $\vect{s}=(2a-c,3b+c-a,a+2c-2b)$.

          We can now show $a>b+c$, $\vr_1>\vr_2+\vr_3$
          and $\vect{s}_1>\vect{s}_2+\vect{s}_3$ by simple computations, concluding the proof.
          Let us start with $a>b+c$.
          Since $C\ve\ne g\ve$, exactly one entry of $(a,b,c)$ exceeds the sum of the other two
          by \Cref{lem:basic}\ref{lem:basic-one}.
          To rule out $b$, use $\vect{s}_3=a+2c-2b>0$, which gives $b<a/2+c<a+c$.
          To rule out $c$, add $\vect{s}_1=2a-c>0$ and $\vr_2=2b-c>0$ to get $2(a+b-c)>0$.
          This leaves only $a$.

          We now show $\vr_1>\vr_2+\vr_3$. Put $h \coloneqq a-b-c>0$.
          By definition, we have
          \[
            \vr_1-\vr_2=2a-3b+c=h+\vect{s}_3>0,\qquad
            \vr_1-\vr_3=3a-2b-3c=3h+b>0.
          \]
          Thus $\vr$ is not a multiple of $\ve$, and since $D\ve=\ve$, neither is $C\rho_3\ve$.
          By~\Cref{lem:basic}\ref{lem:basic-one}, one entry of $\vr$ exceeds the sum of the other two.
          From the two inequalities, this entry is~$\vr_1$.

          A similar argument works for $\vect{s}_1>\vect{s}_2+\vect{s}_3$. Consider the differences
          \[
            \vect{s}_1-\vect{s}_2=3a-3b-2c=3h+c>0,\qquad
            \vect{s}_1+\vect{s}_2-\vect{s}_3=5b-2c=2\vr_2+b>0.
          \]
          The first inequality shows that $\vect{s}$ (and therefore also $C\rho_2\ve$) is not a multiple of $\ve$.
          Then, from \Cref{lem:basic}\ref{lem:basic-one} and the two inequalities, $\vect{s}_1$ is larger than $\vect{s}_2+\vect{s}_3$.
          \qedhere
  \end{itemize}
\end{proof}

\begin{lemma}\label{lem:lambda}
  The relation $L=\{(g,y)\in\N^2:g\mid_\Lambda y\}$ is \kl{\Euclid-definable}.
\end{lemma}

\begin{proof}
  By \Cref{lem:orbit} and $\norm{gM^n\ve}=gs_n$, we have
  \[
    (g,y)\in L\iff
    \exists C\in\N^{3\times3}\,
    \begin{aligned}[t]
      \bigl( & CM=MC\land\Run(C\ve,g)\land y=\norm{C\ve}           \\
             & {}\land\Run(C\rho_2\ve)\land\Run(C\rho_3\ve)\bigr).
    \end{aligned}
  \]
  Indeed, if $(g,y)\in L$, then $g\ge1$ and $y=gs_n$ for some $n\in\N$. The matrix $C=gM^n$ then satisfies all the constraints.
  Conversely, if $C$ satisfies the constraints
  on the right-hand side, then $\Run(C\ve,g)$ implies $g\ge1$.
  By \Cref{lem:orbit}, $C=gM^n$ for some $n\in\N$, so $y=\norm{C\ve}=gs_n$.

  Since $C\ve$ is nonnegative, $\norm{C\ve}$ is just the sum of its entries.
  The matrix $M$, vector $\ve$ and the maps $\rho_i$ are fixed, therefore all terms are linear.
  Moving the two implicit existential quantifiers in $\Run(C\rho_2\ve)$ and $\Run(C\rho_3\ve)$ to the front gives a \kl{positive conjunctive} formula.
\end{proof}

\begin{proof}[Proof of~\Cref{thm:arith}]
  Follows by~\Cref{lem:mult,lem:lambda}, \Cref{ex:euc-div},
  and the DPRM theorem.
\end{proof}

\end{document}